\documentclass[aps,pre,reprint,superscriptaddress,amsmath,amssymb,
  showkeys,floatfix]{revtex4-2}
\usepackage{graphicx}
\usepackage[hidelinks]{hyperref}
\hypersetup{
  pdftitle={Breakdown of return-point memory in the nonreciprocal
    random-field Blume-Capel model},
  pdfauthor={Xudong Wu, Zihua Liu, and Liantuan Xiao},
  pdfkeywords={return-point memory, nonreciprocal interactions,
    random-field Blume-Capel model, zero-temperature dynamics,
    spin oscillations}
}

\begin{document}

\title{Breakdown of return-point memory in the\texorpdfstring{\\}{ }
  nonreciprocal random-field Blume--Capel model}

\author{Xudong Wu}
\affiliation{College of Physics and Optoelectronics, Taiyuan University of
Technology, Taiyuan 030024, China}
\affiliation{Shanxi Key Laboratory of Precision Measurement Physics, Taiyuan
University of Technology, Taiyuan 030024, China}
\affiliation{Key Laboratory of Advanced Transducers and Intelligent Control
System (Ministry of Education and Shanxi Province), Taiyuan University of
Technology, Taiyuan 030024, China}

\author{Zihua Liu}
\email[Contact author: ]{liuzihua@tyut.edu.cn}
\affiliation{College of Physics and Optoelectronics, Taiyuan University of
Technology, Taiyuan 030024, China}
\affiliation{Shanxi Key Laboratory of Precision Measurement Physics, Taiyuan
University of Technology, Taiyuan 030024, China}
\affiliation{Key Laboratory of Advanced Transducers and Intelligent Control
System (Ministry of Education and Shanxi Province), Taiyuan University of
Technology, Taiyuan 030024, China}

\begin{abstract}
A minor hysteresis loop can appear closed even when the spins fail to recover
their original configuration.
We study this breakdown of return-point memory in zero-temperature simulations
of the three-dimensional, two-component random-field Blume--Capel model.
The antisymmetric coupling $K$ between the two spins at each site violates the
no-passing property of ferromagnetic systems.
The probability of exact return then depends on both the update order and the
field history.
We compare two minor loops at $K=0.4J$, with $J$ the nearest-neighbor
ferromagnetic coupling.
At positive magnetization, 76\% of disorder realizations exhibit exact return
when component $A$ is updated first and 0\% when $B$ is updated first.
At negative magnetization, the corresponding fractions are 32\% and 75\%.
We also derive a threshold for a local oscillation that interrupts the field
sweep.
With the field and neighboring spins fixed, a spin pair can alternate between
$(1,0)$ and $(0,1)$ on successive sweeps only if $K>J/2$.
The shared continuous random field cancels in the difference between the two
background fields, leaving only integer multiples of $J$.
\end{abstract}

\maketitle

\section{Introduction}
\label{sec:introduction}

Nonreciprocal interactions can sustain collective oscillations in spin systems
even in the absence of a time-dependent external
field~\cite{ref1,ref2,ref3,ref4,ref5}.
In the two-component nonreciprocal Ising model, each $A$ spin tends to align
with the $B$ spin at the same site.
The $B$ spin, in turn, tends to align antiparallel to the $A$
spin~\cite{ref2,ref6}.
Avni \textit{et al.} showed that this competition can stabilize a swap phase
in three dimensions, in which the two component magnetizations reverse in
alternation~\cite{ref7}.
The onset of collective oscillations depends on nearest-neighbor correlations
within each component~\cite{ref8,ref9}.
For a time-dependent random field, the transition between the disordered and
oscillatory phases can change from continuous to first order as disorder
increases~\cite{ref10}.

Does a nonreciprocal magnet recover its spin configuration on returning to a
reversal field?
Consider a system initially at negative saturation, with all spins equal to
$-1$.
The field increases to $H_1$, decreases to $H_2$, and then increases back to
$H_1$.
Suppose that after each field step the spins relax to a fixed point, where no
further flips occur at that field.
The system exhibits return-point memory (RPM) on this minor loop if every spin
recovers the value it had on the first visit to
$H_1$~\cite{ref11,ref12,ref13,ref14}.

In the ferromagnetic random-field Ising model, the no-passing
property~\cite{ref15,ref16} guarantees exact return under quasistatic
driving~\cite{ref17}.
Consider two configurations subject to the same realization of the quenched
random field.
Suppose that each spin in the first configuration is initially greater than or
equal to its counterpart in the second.
This ordering persists as long as the external field applied to the first
configuration never falls below that applied to the second.
Antisymmetric coupling breaks this ordering mechanism.
Increasing the $B$ spin raises the local field acting on $A$, whereas
increasing the $A$ spin lowers the local field acting on $B$.
The order in which the two spins are updated can therefore affect the final
configuration~\cite{ref18}.

Under quasistatic driving, the no-passing property is sufficient but not
necessary for RPM~\cite{ref19,ref20}.
What determines whether RPM survives when nonreciprocity violates this
property?
Distinct spin configurations can have the same magnetization, so a microscopic
test of RPM must compare the configurations themselves~\cite{ref21,ref22}.
Aldrin \textit{et al.} studied the zero-temperature random-field Blume--Capel
(BC) model on a random regular graph~\cite{ref23}.
They found that the magnetization recovered its value at the reversal field,
although the order in which unstable spins flipped could affect the final
configuration.
Nonreciprocal coupling allows us to examine how the update order affects
microscopic return when the no-passing property no longer holds.

The BC model admits an $s=0$ state in addition to $s=\pm1$~\cite{ref24,ref25}.
In a two-component nonreciprocal BC model, single-ion anisotropies of opposite
sign favor the $s=0$ state in one component, suppressing collective
oscillations and stabilizing a stationary ordered phase~\cite{ref26}.
The $s=0$ state allows two configurations at a site, $(1,0)$ and $(0,1)$, with
the same magnetization but different local fields.
The former lowers the local field acting on $B$, whereas the latter raises the
local field acting on $A$.
If the pair alternates between these configurations on successive sweeps,
measurements of the magnetization after each sweep miss the oscillation.
Baconnier \textit{et al.} showed that couplings of opposite sign can sustain a
cycle of four flips in a pair of binary elements under constant
driving~\cite{ref27}.
In the random-field BC model, a single oscillating pair can prevent the entire
system from reaching a fixed point and interrupt the field sweep.

Here we study how nonreciprocal coupling affects RPM when both components can
enter or leave the $s=0$ state.
In the lattice-gas representation of the BC model, a spin of either
orientation can fill a vacancy ($s=0$)~\cite{ref28}.
The vacancy fraction evolves during a field sweep, allowing us to examine how
vacancies and quenched disorder jointly affect memory in nonreciprocal magnets.
Section~\ref{sec:methods} introduces the model, its zero-temperature dynamics,
and the microscopic criterion for RPM.
In Sec.~\ref{sec:microscopic}, we ask whether apparent closure of a minor
hysteresis loop implies exact return of the spin configuration.
We then examine how the update order and reversal fields affect the fraction
of realizations with exact return (Sec.~\ref{sec:order}).
Section~\ref{sec:split} explores the role of the $s=0$ state in the separation
of the two components' hysteresis loops.
We derive the conditions for local oscillations at fixed field in
Sec.~\ref{sec:cycle} and examine the system-size dependence of the probability
of periodic activity in Sec.~\ref{sec:periodic_activity_size}.
Section~\ref{sec:conclusion} discusses how configuration mismatches and local
oscillations affect the interpretation of RPM tests.
Appendixes~\ref{app:orders} and~\ref{app:steps} examine how the major
hysteresis loop depends on the update order and the field step, respectively.

\section{Model and zero-temperature dynamics}
\label{sec:methods}

\subsection{Two-component BC model with a quenched random field}

\begin{figure}[tb]
\includegraphics[width=\columnwidth]{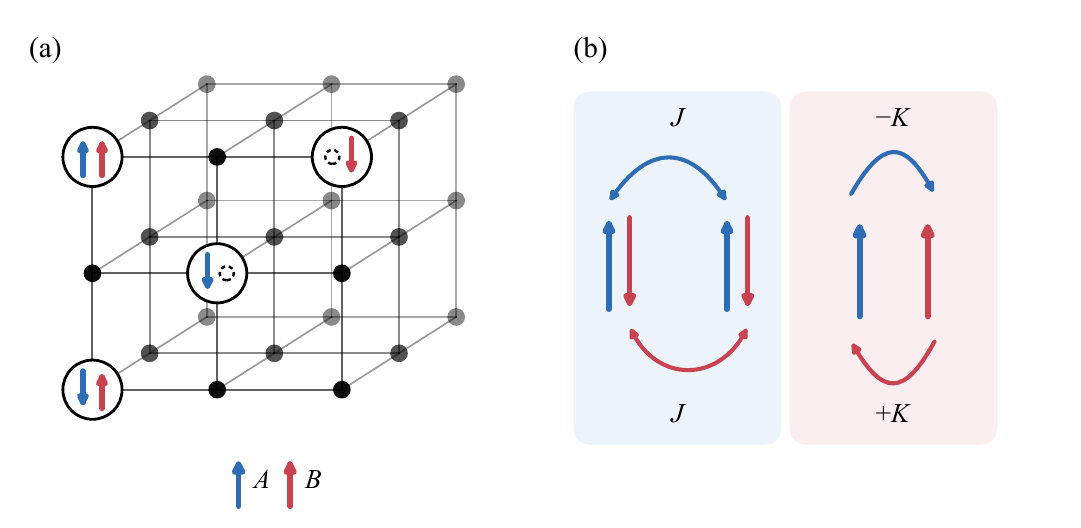}
\caption{Two-component nonreciprocal random-field BC model.
(a) Blue and red denote spins of components $A$ and $B$, respectively.
Up and down arrows represent $+1$ and $-1$, and dashed hollow circles represent $s=0$.
(b) The nearest-neighbor coupling $J$ within each component is reciprocal.
At a given site, $A$ acts on $B$ with coupling $-K$, and $B$ acts on $A$ with
coupling $+K$.
Each curved arrow points to the spin on which the coupling acts.}
\label{fig:nr_rf_bc}
\end{figure}

We consider a simple cubic lattice of linear size $L$ with $N=L^3$ sites and
periodic boundary conditions.
Each site $i$ carries two spins $s_i^A,s_i^B\in\{-1,0,+1\}$
[Fig.~\ref{fig:nr_rf_bc}(a)].
Nearest neighbors within each component interact via a ferromagnetic coupling
$J>0$.
The coupling between components acts only within a site and is antisymmetric,
with strength $+K$ in one direction and $-K$ in the other~\cite{ref2,ref6,ref7}.
In a uniform external field $H$, the local fields are
\begin{equation}
\begin{aligned}
 f_i^A&=g_i^A+Ks_i^B,\\
 f_i^B&=g_i^B-Ks_i^A,\\
 g_i^\alpha&=J\sum_{j\in\mathrm{nn}(i)}s_j^\alpha+h_i+H .
\end{aligned}
\label{eq:fields}
\end{equation}
Here $\alpha=A,B$, and $\mathrm{nn}(i)$ denotes the six nearest neighbors of
site $i$.
The background field $g_i^\alpha$ includes the nearest-neighbor contribution,
the random field, and the external field.
Both spins at site $i$ experience the same Gaussian random field
$h_i\sim\mathcal N(0,\sigma^2)$.
The random field is quenched, so each $h_i$ remains fixed throughout a field
sweep.

For fixed values of all other spins, the local energy of a trial state $s$ has
the BC form~\cite{ref23,ref24,ref25}
\begin{equation}
 E_i^\alpha(s)=-s f_i^\alpha+\Delta s^2,\qquad s=-1,0,+1 .
\label{eq:localenergy}
\end{equation}
We use the same positive crystal field $\Delta$ for both components.
In Ref.~\cite{ref26}, the single-ion anisotropies have opposite signs.
A spin in the $s=0$ state carries no magnetic moment.
As the field changes, either spin can enter or leave this state.
Both spins at a site may simultaneously have zero or nonzero values.
The vacancies thus evolve with the spin configuration, whereas $h_i$ provides
the quenched disorder.

At $K=0$, the components decouple and follow identical trajectories if they
start from the same configuration and use the same site order and random field.
At $K>0$, the two spins at a site exert opposite effects on each other's local
fields [Fig.~\ref{fig:nr_rf_bc}(b)].
A single interaction energy of the form $-K s_i^A s_i^B$ would give the same
coupling coefficient in both local fields.
It cannot generate the opposite signs in Eq.~\eqref{eq:fields}~\cite{ref29}.
We therefore use Eq.~\eqref{eq:localenergy} to compare trial states of one
spin at a time.
Lowering the local energy at every spin flip does not guarantee relaxation to
a fixed point.

\subsection{Spin updates and field sweeps}

We measure energies in units of $J$ and set $J=1$.
At zero temperature, each update selects the state that minimizes
Eq.~\eqref{eq:localenergy}.
We change the spin only if the local energy decreases by more than
$\epsilon=10^{-12}$.
The new value enters all subsequent updates immediately.
In the limit of zero tolerance, the minimizing state is $s=0$ for
$|f_i^\alpha|<\Delta$.
It is $+1$ for $f_i^\alpha>\Delta$ and $-1$ for $f_i^\alpha<-\Delta$.

A single update illustrates how the no-passing property can fail.
Consider $0<K<\Delta$ and $\Delta<g_i^B<\Delta+K$, neglecting the numerical
tolerance.
Compare two configurations that differ only in $s_i^A$, which is 0 in the
first and 1 in the second.
The corresponding local fields acting on $B$ are $g_i^B$ and $g_i^B-K$.
Updating $s_i^B$ gives 1 in the first configuration and 0 in the second.
The first configuration now has the smaller $A$ spin and the larger $B$ spin,
so the configurations are no longer ordered.
The no-passing argument for RPM in ferromagnetic random-field
models~\cite{ref15,ref17,ref19} therefore no longer applies.
We test for RPM directly along each field history.

One sweep consists of one update of each of the $2N$ spins.
Unless otherwise specified, we use the AB update order.
We first update all $A$ spins in a fixed site order, then all $B$ spins in the
same site order.
In a BA sweep, we update all $B$ spins first.
For site-by-site updates, we update both spins at one site before proceeding
to the next.
Some rules use a random permutation of sites or spins, or a random choice of
which component to update first at each site.
We draw each permutation or set of choices once per realization and retain it
for all sweeps, field steps, and paired comparisons across $K$.

After each field step, we hold $H$ fixed and repeat the updates.
A sweep during which no spin changes establishes that the system has reached a
fixed point.
If the full spin configuration recurs with a minimal period of $p>1$ sweeps,
we record periodic activity and stop the field sweep.
We classify a realization as unresolved if neither outcome occurs within
$10^4$ sweeps at a given field.

Starting from negative saturation, we trace the major loop by varying the
field along $-H_{\max}\to H_{\max}\to-H_{\max}$.
To test for RPM, we use the field protocol
\begin{equation}
 -H_{\max}\longrightarrow H_1\longrightarrow H_2\longrightarrow H_1,
 \qquad H_2<H_1 .
\label{eq:protocol}
\end{equation}
In Eq.~\eqref{eq:protocol}, the field first reverses at $H_1$ and reverses
again at $H_2$.
The reversal fields $(H_1,H_2)$ are $(2,0.5)$ for the minor loop at positive
magnetization and $(-0.75,-2)$ for the minor loop at negative magnetization.
Unless otherwise specified, $L=48$, $\Delta=4.5$, $\sigma=2$, $H_{\max}=20$,
and the field step is $dH=0.01$.
For a given system size and disorder strength, we use the same disorder
realizations at different values of $K$.

\begin{figure*}[!t]
\includegraphics[width=0.87\textwidth]{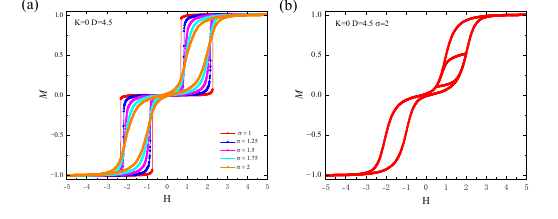}
\caption{Hysteresis loops for decoupled components ($K=0$) at $L=48$.
The label $D$ denotes the crystal field $\Delta=4.5$.
(a) Major loops for disorder strengths $\sigma=1$ to 2 in steps of 0.25.
Increasing the disorder broadens both magnetization jumps.
(b) Major loop and minor loop at positive magnetization for $\sigma=2$.
The minor loop starts on the ascending branch at $H_1=2$.
The field decreases to $H_2=0.5$ and then increases to $H_1$.}
\label{fig:base}
\end{figure*}

\subsection{Magnetization and microscopic criterion for return}

We define the component magnetizations $M_\alpha$, the magnetization per spin
$M$, and the fraction $\rho_0$ of spins in the $s=0$ state as
\begin{equation}
 M_\alpha=\frac{1}{N}\sum_i s_i^\alpha,\qquad M=\frac{M_A+M_B}{2},
\label{eq:magnetization}
\end{equation}
\begin{equation}
 \rho_0=\frac{1}{2N}\sum_{i,\alpha}\mathbf 1(s_i^\alpha=0).
\label{eq:zerofraction}
\end{equation}
Here $\mathbf 1$ is the indicator function.
Each site can contribute zero, one, or two spins to the count in
Eq.~\eqref{eq:zerofraction}.

Let $\mathcal C_1$, $\mathcal C_2$, and $\mathcal C'_1$ denote the fixed
points on the first visit to $H_1$, at $H_2$, and on the return to $H_1$,
respectively.
The Hamming distance $d_{\mathrm H}$ counts the spins that differ between two
configurations.
We define the counts and corresponding fractions
\begin{equation}
\begin{aligned}
 N_{\mathrm{exc}}&=d_{\mathrm H}(\mathcal C_1,\mathcal C_2),&
 f_{\mathrm{exc}}&=\frac{N_{\mathrm{exc}}}{2N},\\
 N_{\mathrm{return}}&=d_{\mathrm H}(\mathcal C_1,\mathcal C'_1),&
 f_{\mathrm{return}}&=\frac{N_{\mathrm{return}}}{2N}.
\end{aligned}
\label{eq:distances}
\end{equation}
The first distance counts spins that differ between the two reversal fields.
The second counts spins that fail to recover their initial values at $H_1$.
A spin contributes nothing to either distance if its values at the
corresponding endpoints agree, regardless of how often it flipped in between.

We test for exact return on nontrivial minor loops that reach a fixed point at
every field step.
We require that $\mathcal C_1$ be unsaturated and that $N_{\mathrm{exc}}>0$.
Exact return corresponds to $N_{\mathrm{return}}=0$, whereas a configuration
mismatch ($N_{\mathrm{return}}>0$) signals a breakdown of RPM.
If periodic activity interrupts the field sweep, the return test cannot be
completed.

We denote the fractions of realizations with exact return, a configuration
mismatch, and periodic activity by $P_{\mathrm{RPM}}$, $P_{\mathrm{broken}}$,
and $P_{\mathrm{active}}$, respectively.
The denominator in each case is the total number of disorder realizations.
We count trivial returns and unresolved realizations separately.
The relation $P_{\mathrm{broken}}=1-P_{\mathrm{RPM}}$ holds only if every
realization completes a nontrivial minor loop.

\section{Results}

\subsection{Microscopic return on a minor hysteresis loop}
\label{sec:microscopic}

\begin{figure*}[!t]
\includegraphics[width=0.87\textwidth]{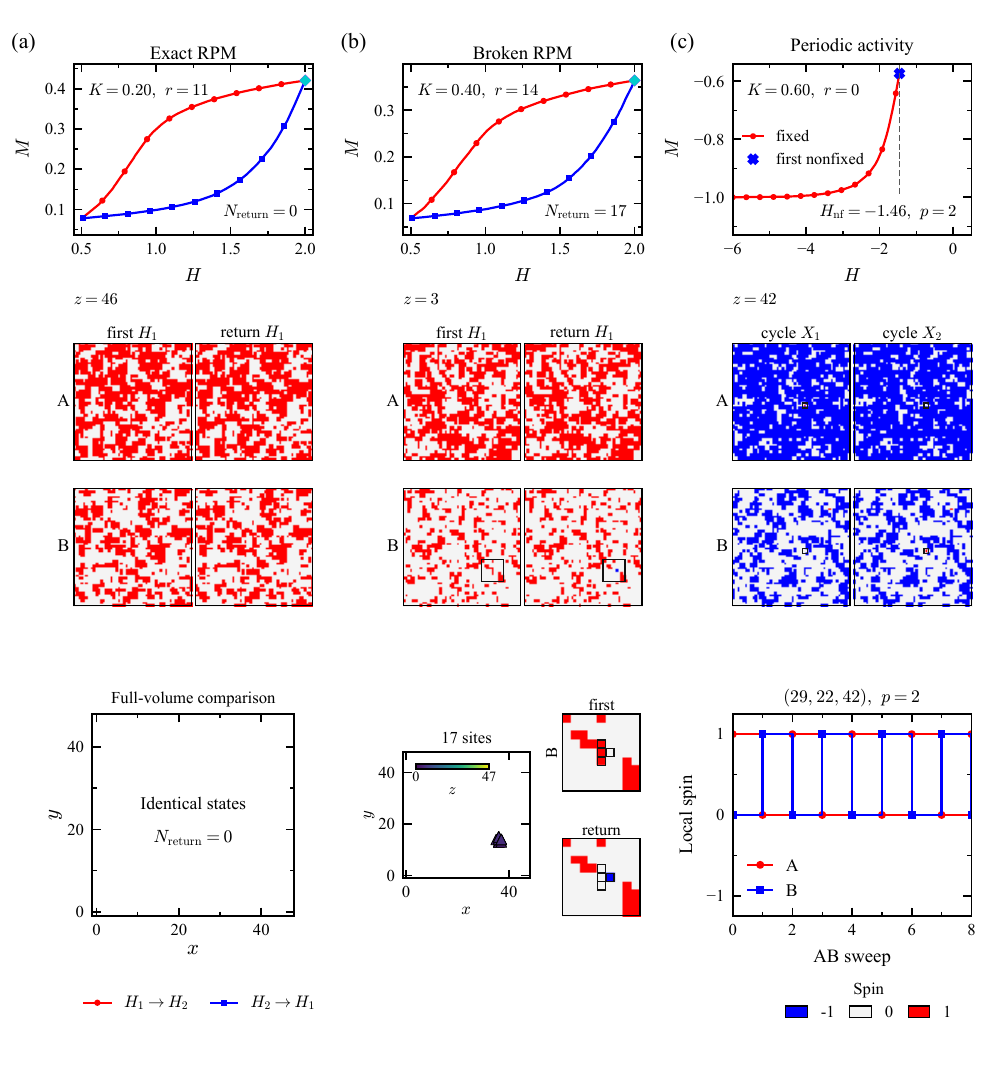}
\caption{Magnetization and spin configurations for three disorder realizations
indexed by $r$.
We use AB updates with $L=48$ and $(H_1,H_2)=(2,0.5)$.
(a) Exact return ($K=0.2$, $r=11$).
(b) Configuration mismatch involving 17 spins ($K=0.4$, $r=14$).
(c) Periodic activity at $H=-1.46$ on the initial ascending branch ($K=0.6$,
$r=0$).
In the top row, red and blue denote the descending and ascending branches of
the minor loop.
The cyan diamond marks $H_1$ and the blue cross marks the onset of periodic
activity.
The middle row shows slices of both components at the indicated $z$
coordinates.
Panels (a) and (b) compare the two visits to $H_1$, and (c) compares
successive sweeps ($X_1,X_2$).
Red, white, and blue denote $+1$, 0, and $-1$, respectively.
The bottom row shows (a) a comparison over the entire lattice, (b) the
mismatch projected onto the $xy$ plane and enlarged views of component $B$,
and (c) both spins at one site after each sweep.}
\label{fig:fates}
\end{figure*}

For $K=0$, the major loops of the two components coincide
[Fig.~\ref{fig:base}(a)].
As the field increases, many spins first change from $-1$ to 0 and then from 0
to $+1$.
The two changes occur over distinct field intervals, giving rise to the double
hysteresis loop characteristic of the BC model~\cite{ref23,ref30}.
Stronger disorder broadens the distribution of external fields at which
individual spins become unstable, smoothing the magnetization jumps.

In the realization shown in Fig.~\ref{fig:base}(b), the magnetization
decreased from $0.515417$ to $0.104555$ as the field decreased from $H_1=2$ to
$H_2=0.5$.
Over the same interval, $\rho_0$ increased from $0.484203$ to $0.885715$.
The increase in $\rho_0$ nearly matched the decrease in $M$, indicating that
spins entering the $s=0$ state accounted for most of the magnetization loss.
In all, $90\,876$ spins had different values at $H_1$ and $H_2$, giving
$f_{\mathrm{exc}}=0.410862$.
On returning to $H_1$, all $221\,184$ spins recovered their original values.
For these reversal fields and $K=0$, all 100 disorder realizations at each of
the six sizes $L=24,32,40,48,56,64$ exhibited exact return.

The minor loops in Figs.~\ref{fig:fates}(a) and \ref{fig:fates}(b) both appear
to close at $H_1$, yet only the first exhibits exact return.
At $K=0.2$, approximately $34.3\%$ of the spins differed between the two
reversal fields, yet every spin returned to its original value.
At $K=0.4$, the system again reached a fixed point at every field step, but 17
spins failed to return.
The 17 mismatched spins in Fig.~\ref{fig:fates}(b) project onto just six
positions in the $xy$ plane because some share the same $x$ and $y$
coordinates.
The enlarged views show the changes in component $B$ in one slice.

Each mismatched spin can change by at most 2.
Equations~\eqref{eq:magnetization} and~\eqref{eq:distances} therefore give the
bound
\begin{equation}
 \bigl|M(\mathcal C'_1)-M(\mathcal C_1)\bigr|\le 2 f_{\mathrm{return}} .
\label{eq:magbound}
\end{equation}
For the realization in Fig.~\ref{fig:fates}(b),
$f_{\mathrm{return}}\simeq7.69\times10^{-5}$, so the magnetization difference
is at most $1.54\times10^{-4}$.
Changes of opposite sign can also cancel, leaving the magnetization unchanged
even when the configurations differ.

The local update rule constrains the spatial distribution of mismatched spins.
Suppose that all neighboring spins of site $i$ have the same values on the two
visits to $H_1$.
Assume also that the relevant local fields differ from both $\pm\Delta$ by
more than $\epsilon$, so each update has a unique outcome.
With the neighbors fixed, the two spins at a fixed point satisfy
$s_i^A=F_A(s_i^B)$ and $s_i^B=F_B(s_i^A)$.
By Eq.~\eqref{eq:fields}, $F_A$ is nondecreasing and $F_B$ is nonincreasing.
Their composition $F_A\circ F_B$ is nonincreasing and hence has at most one
fixed point.
Under these conditions, a mismatch at site $i$ requires a mismatch at one or
more of its nearest neighbors.
The nonreciprocal coupling at an isolated site cannot sustain two distinct
stable configurations for the same neighboring spins.

At $K=0.6$, relaxation itself can fail [Fig.~\ref{fig:fates}(c)].
During the initial increase in field, the two spins at one site began to
oscillate at $H=-1.46$, before the field reached $H_1$.
With the field held fixed, the full spin configuration repeated every two
sweeps.
Periodic activity interrupted the field sweep, so no second configuration at
$H_1$ was available for comparison.

\subsection{Dependence on update order and reversal fields}
\label{sec:order}

If the first spin updated at a site flips, it changes the local field acting
on the second spin.
Table~\ref{tab:orders} compares 11 update rules for the minor loop at positive
magnetization.
At $K=0$, all realizations exhibited exact return for every update rule.
At $K=0.1$, the fraction of realizations with exact return was $99\%$ when $A$
was updated first and zero when $B$ was updated first.
Choosing the component order at random for each site gave
$P_{\mathrm{RPM}}=8\%$.
A random permutation of all spins gave $P_{\mathrm{RPM}}=4\%$.
Every realization completed the minor loop, so configuration mismatches
accounted for the entire reduction in $P_{\mathrm{RPM}}$.

\begin{table*}[t]
\caption{Fraction of realizations with exact return, $P_{\mathrm{RPM}}$, for
11 update rules at $L=48$ and $(H_1,H_2)=(2,0.5)$.
All 100 disorder realizations at each parameter value completed the minor loop.
A random site order is a permutation of the $N$ lattice sites.
The last row uses a single permutation of all $2N$ spins.
All random choices remain fixed throughout the field sweep for each
realization.}
\label{tab:orders}
\begin{ruledtabular}
\begin{tabular}{llrrrr}
Site order & Order of spin updates & $K=0$ & $K=0.05$ & $K=0.1$ & $K=0.4$\\
\hline
Fixed & All $A$, then all $B$ & 100\% & 100\% & 99\% & 76\%\\
Fixed & All $B$, then all $A$ & 100\% & 29\% & 0\% & 0\%\\
Fixed & $A$ then $B$ at each site & 100\% & 100\% & 99\% & 76\%\\
Fixed & $B$ then $A$ at each site & 100\% & 29\% & 0\% & 0\%\\
Fixed & Random choice of AB or BA at each site & 100\% & 52\% & 8\% & 0\%\\
Random & All $A$, then all $B$ & 100\% & 100\% & 99\% & 77\%\\
Random & All $B$, then all $A$ & 100\% & 28\% & 0\% & 0\%\\
Random & $A$ then $B$ at each site & 100\% & 100\% & 99\% & 77\%\\
Random & $B$ then $A$ at each site & 100\% & 28\% & 0\% & 0\%\\
Random & Random choice of AB or BA at each site & 100\% & 53\% & 8\% & 0\%\\
--- & Random permutation of all $2N$ spins & 100\% & 50\% & 4\% & 0\%\\
\end{tabular}
\end{ruledtabular}
\end{table*}

Table~\ref{tab:orders} contains four pairs of rules that give identical
results at every $K$.
This equivalence follows directly from Eq.~\eqref{eq:fields}.
For $i\ne j$, updating $s_i^A$ leaves the local field acting on $s_j^B$
unchanged, and conversely.
The two updates therefore commute.
In a site-by-site AB sweep, each $B$ update can be moved past all subsequent
$A$ updates without changing the site order within either component.
This gives the rule in which all $A$ spins are updated before all $B$ spins.
The argument also holds for BA updates.
For any common permutation of the sites, the two equivalent rules give
identical configurations at the end of every sweep.

\begin{figure*}[!t]
\includegraphics[width=0.85\textwidth]{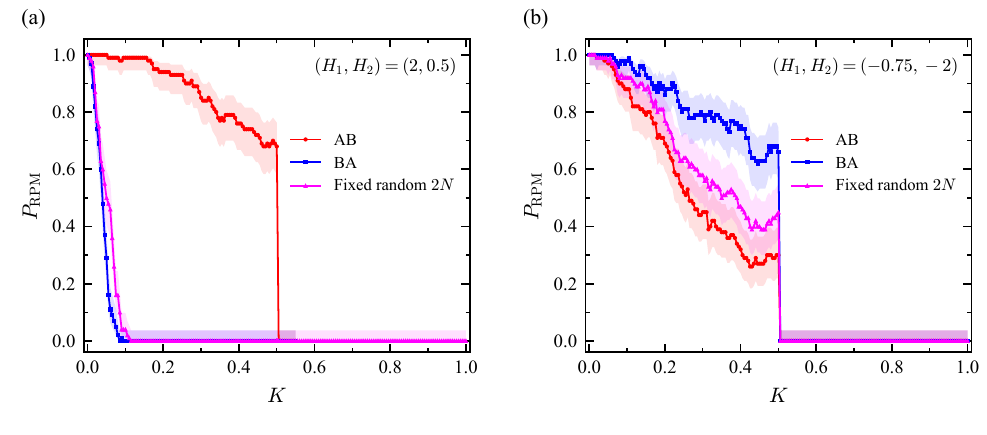}
\caption{Fraction of realizations with exact return as a function of $K$ for
two pairs of reversal fields.
(a) Minor loop at positive magnetization, $-20\to2\to0.5\to2$.
(b) Minor loop at negative magnetization, $-20\to-0.75\to-2\to-0.75$.
Red and blue denote the AB and BA update orders, respectively, with a fixed
site order.
Magenta denotes a fixed random permutation of all $2N$ spins.
Each point represents 100 disorder realizations at $L=48$.
Shading indicates pointwise 95\% Wilson confidence intervals.}
\label{fig:protocols}
\end{figure*}

Exchanging the order of the two updates at a single site changes the feedback
between the spins.
At $K=0.4$, replacing the fixed site order by a random site order changed
$P_{\mathrm{RPM}}$ from $76\%$ to $77\%$ for AB updates.
For BA updates, $P_{\mathrm{RPM}}$ remained zero for both site orders.
At these reversal fields, the component order thus had a much larger effect on
microscopic return than the site order.
Appendix~\ref{app:orders} compares the major loops for the same update rules.

\begin{table}[tb]
\caption{Values of $P_{\mathrm{RPM}}$ at $K=0.4$ in Fig.~\ref{fig:protocols}.
All 100 realizations in each group completed the minor loop.
The last column gives results for a fixed random permutation of all $2N$
spins.}
\label{tab:protocols}
\begin{ruledtabular}
\begin{tabular}{llrrr}
Sign of $M$ & $(H_1,H_2)$ & AB & BA & Random\\
\hline
Positive & $(2,0.5)$ & $76\%$ & $0\%$ & $0\%$\\
Negative & $(-0.75,-2)$ & $32\%$ & $75\%$ & $47\%$\\
\end{tabular}
\end{ruledtabular}
\end{table}

Which update order favors exact return depends on the reversal fields
[Fig.~\ref{fig:protocols}].
At $K=0.4$ and positive magnetization, $P_{\mathrm{RPM}}$ was 76 percentage
points higher for AB than for BA updates [Table~\ref{tab:protocols}].
At negative magnetization, it was 43 percentage points higher for BA than for
AB updates.
With a fixed random permutation of all spins, $P_{\mathrm{RPM}}$ increased
from zero to $47\%$ between the two protocols.
Both protocols start from negative saturation but span different field
intervals, $H_1-H_2=1.5$ and $1.25$, respectively.
The comparison therefore probes the full field history and does not isolate
the effect of the sign of the magnetization.

Just above $K=0.5$, $P_{\mathrm{RPM}}$ falls sharply to zero in
Fig.~\ref{fig:protocols}.
Because its denominator includes realizations that never complete the minor
loop, $P_{\mathrm{RPM}}$ alone no longer determines the fraction with a
configuration mismatch.
To identify the origin of this drop, we first examine the role of the $s=0$
state in hysteresis and then consider local oscillations at fixed field.

\subsection{Separation of the hysteresis loops and the role of the
\texorpdfstring{$s=0$}{s=0} state}
\label{sec:split}

\begin{figure}[tb]
\includegraphics[width=\columnwidth,trim=16bp 16bp 15bp 14bp,
  clip]{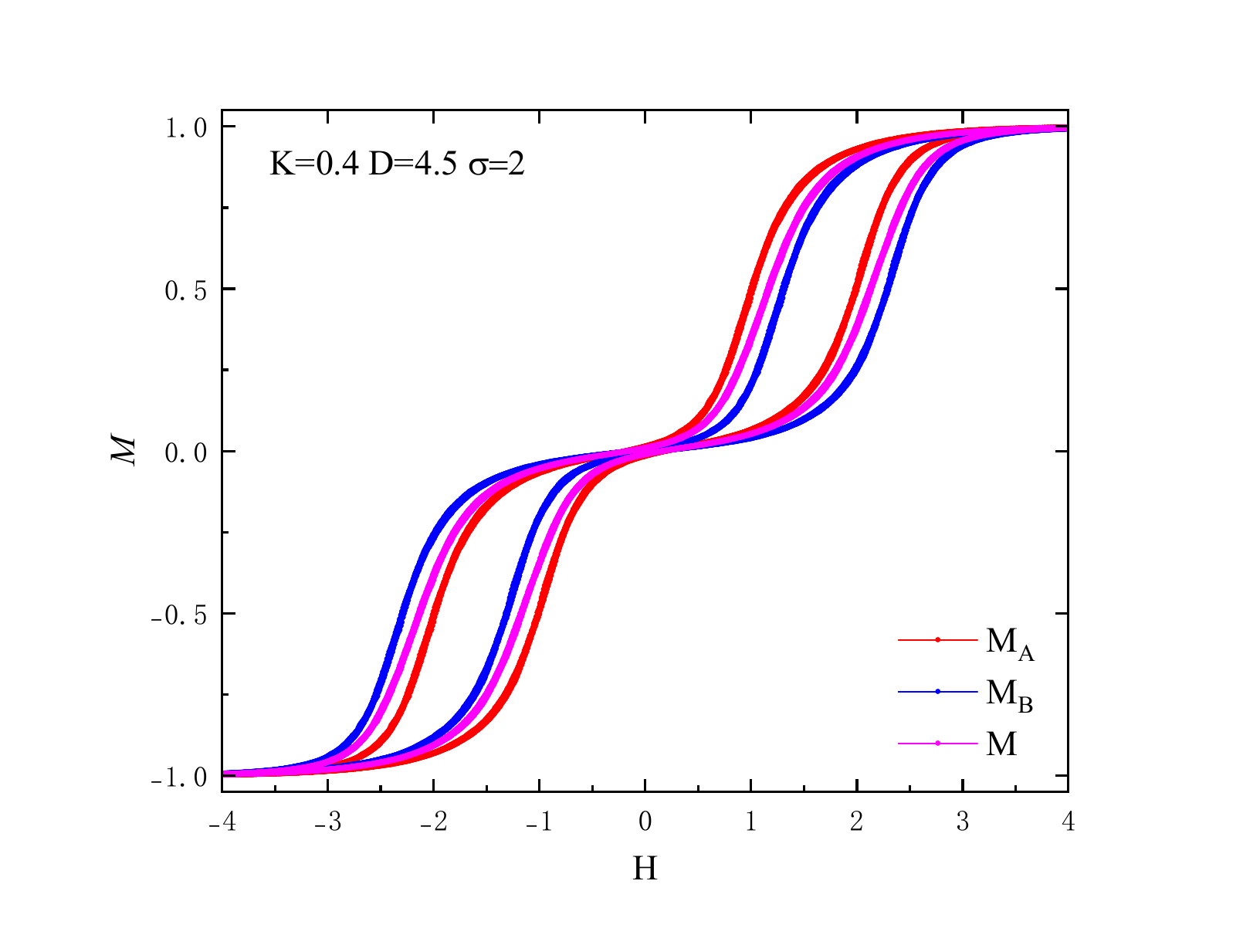}
\caption{Major loops of the two components for AB updates at $L=48$, $K=0.4$,
and $\sigma=2$.
The label $D$ denotes the crystal field $\Delta=4.5$.
The field follows $-20\to20\to-20$ with $dH=0.01$.
Only the interval $-4\le H\le4$ is shown.
Red, blue, and magenta denote $M_A$, $M_B$, and $M$, respectively.}
\label{fig:split}
\end{figure}

The major loops of the two components separate at $K=0.4$
[Fig.~\ref{fig:split}].
On the ascending branch, $M_B$ approaches zero first at negative
magnetization, whereas $M_A$ approaches positive saturation first at positive
magnetization.
The same pattern emerges on the descending branch.
Component $B$ responds first as spins enter the $s=0$ state, and component $A$
responds first as spins leave it.
Averaging the two component magnetizations obscures this difference in their
response.

Consider a site where both spins switch between 0 and the same nonzero value
$\eta=\pm1$.
Write $s_i^\alpha=\eta n_i^\alpha$, where $n_i^\alpha\in\{0,1\}$.
From Eq.~\eqref{eq:localenergy}, the local energy difference $\Delta
E_i^\alpha(\eta)=E_i^\alpha(\eta)-E_i^\alpha(0)$ is
\begin{equation}
\begin{aligned}
 \Delta E_i^A(\eta)&=\Delta-\eta g_i^A-Kn_i^B,\\
 \Delta E_i^B(\eta)&=\Delta-\eta g_i^B+Kn_i^A .
\end{aligned}
\label{eq:occupancy}
\end{equation}
When $s_i^B=\eta$, the coupling lowers the energy of the state $s_i^A=\eta$ by
$K$ relative to the $s_i^A=0$ state.
When $s_i^A=\eta$, the coupling raises the energy of the state $s_i^B=\eta$ by
$K$ relative to the $s_i^B=0$ state.
For comparable background fields, $A$ tends to remain in the nonzero state,
whereas $B$ tends to return to 0.
Both energy shifts are independent of the sign of $\eta$, accounting for the
separation of the loops on both sides of $H=0$.

If both spins are initially zero, neither coupling term contributes to
Eq.~\eqref{eq:occupancy}.
As soon as one spin leaves the $s=0$ state, the stability of the other changes.
An $A$ spin that changes first suppresses the transition of $B$ to the same
nonzero state.
A $B$ spin that changes first favors the corresponding transition of $A$.
Whether this difference persists when the field returns to $H_1$ also depends
on how the neighboring spins evolve.

\subsection{Local oscillations at fixed field}
\label{sec:cycle}

In the realization shown in Fig.~\ref{fig:fates}(c), the spins at site
$(29,22,42)$ alternated between $(1,0)$ and $(0,1)$ at the ends of successive
AB sweeps.
The external field remained fixed at $H=-1.46$, and none of the nearest
neighbors changed.
Following the individual updates, we obtain the cycle
\begin{equation}
 (1,0)\xrightarrow{A}(0,0)\xrightarrow{B}(0,1)
 \xrightarrow{A}(1,1)\xrightarrow{B}(1,0).
\label{eq:cycle}
\end{equation}
In the first sweep, $A$ flips to 0.
This removes the negative contribution to the local field acting on $B$, which
then flips to $+1$.
In the second sweep, $B$ raises the local field acting on $A$ enough to drive
$A$ to $+1$.
This flip drives $B$ back to 0.
The period is thus $p=2$ sweeps.
At the end of each sweep, the pair contributes $1/(2N)$ to both $M$ and
$\rho_0$ [Eqs.~\eqref{eq:magnetization} and~\eqref{eq:zerofraction}].
Measurements of these two quantities after each sweep therefore miss the
oscillation.
Cycles of four flips also occur in coupled bistable systems with active
elements~\cite{ref27}.

\begin{figure*}[!t]
\includegraphics[width=0.80\textwidth]{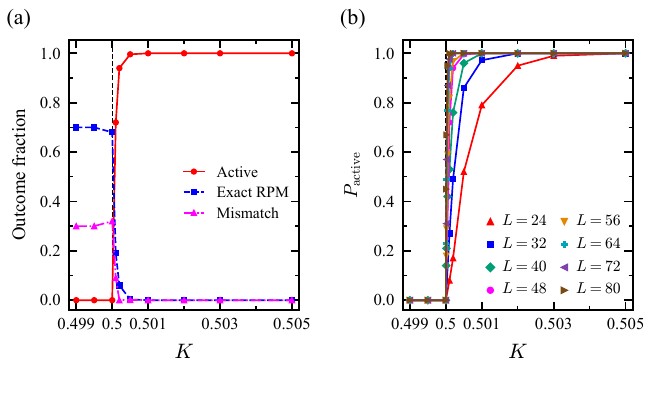}
\caption{Outcomes of the field sweep near the threshold for local oscillations.
We use AB updates with $(H_1,H_2)=(2,0.5)$, $\Delta=4.5$, $\sigma=2$, and
$dH=0.01$.
(a) Fractions of all disorder realizations at $L=48$ exhibiting periodic
activity (red circles), exact return (blue squares), or a configuration
mismatch (magenta triangles).
(b) Fraction exhibiting periodic activity for $L=24,32,40,48,56,64,72,80$.
The vertical dashed line marks $K=J/2=0.5$.}
\label{fig:onset}
\end{figure*}

Under what conditions can this cycle persist?
With the external field and the neighboring spins fixed, both $g_i^A$ and
$g_i^B$ are constant.
The $A$ spin must flip from 1 to 0 when $s_i^B=0$ and back to 1 when $s_i^B=1$.
Thus $g_i^A$ and $g_i^A+K$ must lie on opposite sides of $\Delta$.
Likewise, the two flips of $B$ require $g_i^B-K$ and $g_i^B$ to lie on
opposite sides of $\Delta$.
For $0<K<\Delta$ and a numerical tolerance $\epsilon$, the conditions for the
four flips are
\begin{equation}
\begin{aligned}
 \Delta-K+\epsilon &<g_i^A<\Delta-\epsilon,\\
 \Delta+\epsilon &<g_i^B<\Delta+K-\epsilon .
\end{aligned}
\label{eq:localwindow}
\end{equation}

The difference $d=g_i^B-g_i^A$ must therefore satisfy
$2\epsilon<d<2K-2\epsilon$.
Both the continuous random field $h_i$ and the external field $H$ cancel in
this difference, leaving
\begin{equation}
 d=J\sum_{j\in\mathrm{nn}(i)}(s_j^B-s_j^A).
 \label{eq:fielddiff}
\end{equation}
Since the spins take integer values, $d$ is an integer multiple of $J$.
The $s=0$ state allows the two spins at a neighboring site to differ by one,
so the smallest positive value of $d$ is $J$.
Equation~\eqref{eq:localwindow} thus requires $K>J/2+\epsilon$, or $K>J/2$ in
the limit $\epsilon\to0$.

This threshold depends on the two components sharing the same random field.
If they experienced independent continuous random fields, the right-hand side
of Eq.~\eqref{eq:fielddiff} would contain an additional term $h_i^B-h_i^A$.
The field difference could then take a continuous range of values.

For $J/2+\epsilon<K<J$, the only allowed positive field difference is $d=J$.
Setting $g_i^B=g_i^A+J$ in Eq.~\eqref{eq:localwindow} gives the intersection
of the two intervals,
\begin{equation}
 \Delta-K+\epsilon<g_i^A<\Delta+K-J-\epsilon .
 \label{eq:overlap}
\end{equation}
For fixed neighbors and $h_i$, a change in $H$ shifts $g_i^A$ by the same
amount.
The cycle can therefore persist over a field interval of width
$2K-J-2\epsilon$.
The continuous random field shifts this interval along the field axis, while
the discrete nearest-neighbor contribution determines the coupling at which it
opens.
Thus $J/2$ is the threshold for the local cycle in Eq.~\eqref{eq:cycle} as
$\epsilon\to0$.
For the cycle to occur during a field sweep, the neighbors must adopt the
required configuration and the field must enter the corresponding interval.

\subsection{System-size dependence of periodic activity}
\label{sec:periodic_activity_size}

A single pair of persistently oscillating spins prevents the entire system
from reaching a fixed point.
Figure~\ref{fig:onset}(a) distinguishes such realizations from those with a
configuration mismatch after a completed minor loop.
At $L=48$ and $K=0.5$, $68\%$ of realizations exhibited exact return and the
remaining $32\%$ had a configuration mismatch.
At $K=0.5001$, the corresponding fractions fell to $19\%$ and $9\%$,
respectively, as periodic activity interrupted the field sweep in $72\%$ of
realizations.
Both fractions fell because fewer realizations completed the minor loop.
Among those that did, the fraction with exact return was
$19/(19+9)\simeq68\%$, nearly the same as at $K=0.5$.

At $L=48$, $P_{\mathrm{active}}$ rose from $0.72$ to $0.94$ as $K$ increased
from $0.5001$ to $0.5002$.
At $K=0.501$, every realization exhibited periodic activity.
All periodic trajectories detected at this size had a minimal period of two
sweeps.
At fixed $K=0.5001$, $P_{\mathrm{active}}$ increased from $0.08$ to 1 as $L$
increased from 24 to 80 [Fig.~\ref{fig:onset}(b)].
Thus, in larger systems, most realizations exhibit periodic activity even when
$K$ barely exceeds the local threshold.
This probability measures how often a realization contains at least one
persistent oscillation.
It provides no direct estimate of the fraction of spins that oscillate.

To estimate the size dependence, let $q(K)$ be the mean number of events per
unit volume that trigger an oscillation along a given field history.
If events are rare and approximately independent across regions, the
probability of observing no periodic activity is given by the Poisson
approximation
\begin{equation}
 1-P_{\mathrm{active}}\simeq\exp[-L^3q(K)] .
 \label{eq:poisson}
\end{equation}
Suppose that near the threshold $q(K)$ is proportional to the width of the
interval in Eq.~\eqref{eq:overlap}.
Neglecting $\epsilon$, Eq.~\eqref{eq:poisson} then suggests $L^3(K-J/2)$ as a
scaling variable for comparing different system sizes.
Both the independence assumption and the linear dependence of $q(K)$ on the
interval width require further tests.
For example, at $K=0.5001$ the interval has a width of only $2\times10^{-4}$,
one fiftieth of the field step.
Changing the field step or the initial field can therefore affect whether a
simulation detects an oscillation.
The tests of the major loop in Appendix~\ref{app:steps} probe a different
field scale.

\section{Discussion}
\label{sec:conclusion}

In the three-dimensional, two-component nonreciprocal random-field BC model,
apparent closure of a minor hysteresis loop can conceal a breakdown of
microscopic RPM.
In Fig.~\ref{fig:fates}(b), 17 spins failed to recover their original values
when the field returned to $H_1$.
Equations~\eqref{eq:distances} and~\eqref{eq:magbound} place an upper bound of
$N_{\mathrm{return}}/L^3$ on the difference in magnetization between the two
visits to $H_1$.
For a fixed number of mismatched spins, the largest possible difference in
magnetization therefore decreases as the system grows.

The no-passing property guarantees RPM under quasistatic
driving~\cite{ref17,ref19}.
Even when nonreciprocal coupling violates this property, exact return remains
possible along particular field histories.
At $K=0.4$, every realization in Table~\ref{tab:protocols} completed the minor
loop, yet the choice of reversal fields determined which update order favored
exact return.
At positive magnetization, $P_{\mathrm{RPM}}$ was 76 percentage points higher
when we updated $A$ first.
At negative magnetization, it was 43 percentage points higher when we updated
$B$ first.

The local stability of the $s=0$ state helps explain why the update order
matters.
If $A$ leaves this state first, it inhibits a transition of $B$ to the same
nonzero state.
If $B$ leaves first, it favors the corresponding transition of $A$.
These effects are independent of the sign of the magnetization
[Eq.~\eqref{eq:occupancy}], but the dominant spin flips differ between the two
minor loops.
At positive magnetization, decreasing the field drives more spins into the
$s=0$ state, and $0\to+1$ flips dominate the ascending branch.
At negative magnetization, decreasing the field drives more spins into the
$-1$ state, and $-1\to0$ flips dominate the ascending branch.
The same update order thus affects transitions out of the $s=0$ state on one
ascending branch and into it on the other.

For a given external field and configuration of neighboring spins, a spin pair
has at most one stable configuration if each local update has a unique outcome.
Consequently, a mismatch between fixed points must involve neighboring sites.
A local oscillation can persist at a single site.
The shared quenched random field cancels in the difference between the two
background fields.
Because the spins can take the value 0, the smallest positive contribution to
this difference from the nearest neighbors is $J$.
The cycle in Eq.~\eqref{eq:cycle} therefore requires $K>J/2$.
The configuration mismatches observed at $K=0.4$ establish that RPM can break
down below this threshold.

The oscillating pair alternates between $(1,0)$ and $(0,1)$ at the ends of
successive AB sweeps.
Its contribution to the magnetization remains the same, yet this pair alone
can prevent the entire system from reaching a fixed point.
In Fig.~\ref{fig:onset}(a), $P_{\mathrm{RPM}}$ fell from $68\%$ to $19\%$ as
$K$ increased from $0.5$ to $0.5001$.
Among realizations that completed the minor loop, the fraction with exact
return remained close to $68\%$ at both couplings.
Thus $P_{\mathrm{RPM}}$ falls sharply because local oscillations interrupt the
field sweep.
Larger systems are more likely to exhibit these oscillations
[Fig.~\ref{fig:onset}(b)].

These results suggest several ways to probe microscopic magnetic memory.
In magnetic thin films, comparing domain patterns on
successive visits to a
reversal field could reveal local rearrangements that are difficult to resolve
in magnetization curves.
In studies of magnetic avalanches, varying the update order could
reveal
spatial correlations between avalanche paths and regions of configuration
mismatch.
In nonreciprocal Ising models, measuring both the
fraction of oscillating
spins and the oscillation amplitudes of the component magnetizations could
help distinguish local from collective oscillations.

\begin{acknowledgments}
This work was supported by the Natural Science Foundation of Shanxi Province (Grant No.~202503021212029).
\end{acknowledgments}

Xudong Wu developed the software and
wrote the original draft. Zihua Liu developed the methodology and supervised the research. 

\section*{Data Availability}
The data supporting this study are available from the corresponding authors
upon reasonable request.

\section*{Conflicts of Interest}
The authors declare no conflicts of interest.

\begin{figure*}[!t]
\includegraphics[width=0.99\textwidth]{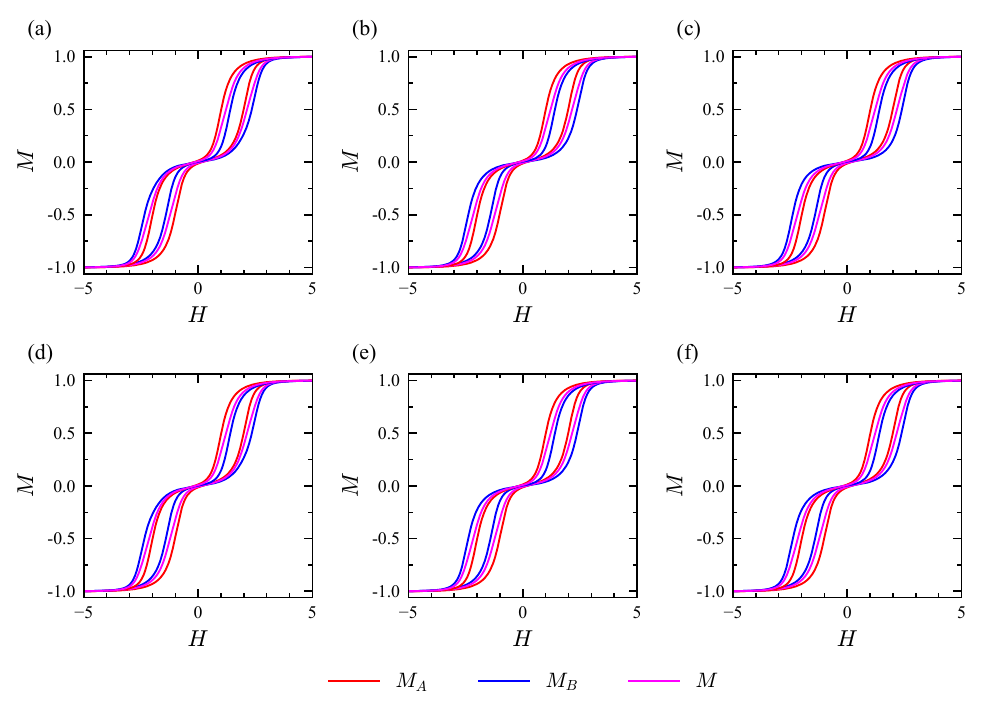}
\caption{Major hysteresis loops for six update orders.
The site order is fixed in (a) and (b) and chosen at random for each
realization in (c)--(e).
In (a) and (d), all $B$ spins are updated before all $A$ spins.
In (c), all $A$ spins are updated first.
Panels (b) and (e) show site-by-site updates with a random choice of AB or BA
at each site.
Panel (f) uses a single random permutation of all $2N$ spins.
Red, blue, and magenta denote $M_A$, $M_B$, and $M$, respectively.
Solid lines of the same color show both branches over $-5\le H\le5$.}
\label{fig:order-loops}
\end{figure*}

\appendix

\section{Effect of update order on the major hysteresis loop}
\label{app:orders}

To compare the sensitivity of microscopic return and macroscopic hysteresis to
the update order, we applied all 11 rules in Table~\ref{tab:orders} to the
same ten disorder realizations ($r=0$--9).
We used $L=48$, $J=1$, $K=0.4$, $\Delta=4.5$, $\sigma=2$, and $dH=0.01$.
The field followed $-20\to20\to-20$.
Every realization reached a fixed point at each field step.
For each realization, we kept all random permutations and choices of component
order fixed throughout the field sweep.

As shown in Sec.~\ref{sec:order}, four pairs of rules yield identical
configurations at the end of each sweep, leaving seven distinct update orders.
Figure~\ref{fig:split} shows AB updates with a fixed site order, and
Fig.~\ref{fig:order-loops} shows the other six cases.

Exchanging the component order in Figs.~\ref{fig:order-loops}(c)
and~\ref{fig:order-loops}(d) has little effect on the shape of the major loop
or the relative positions of the two component curves.
For these same two update orders at $K=0.4$, however, $P_{\mathrm{RPM}}$ was
$77\%$ and zero, respectively, for the minor loop at positive magnetization
[Table~\ref{tab:orders}].
The magnetization is an average over the entire lattice, whereas a single
mismatched spin suffices to rule out exact return.
Thus two update orders can produce nearly indistinguishable major loops yet
give very different probabilities of exact return.

\begin{figure*}[!t]
\includegraphics[width=0.79\textwidth]{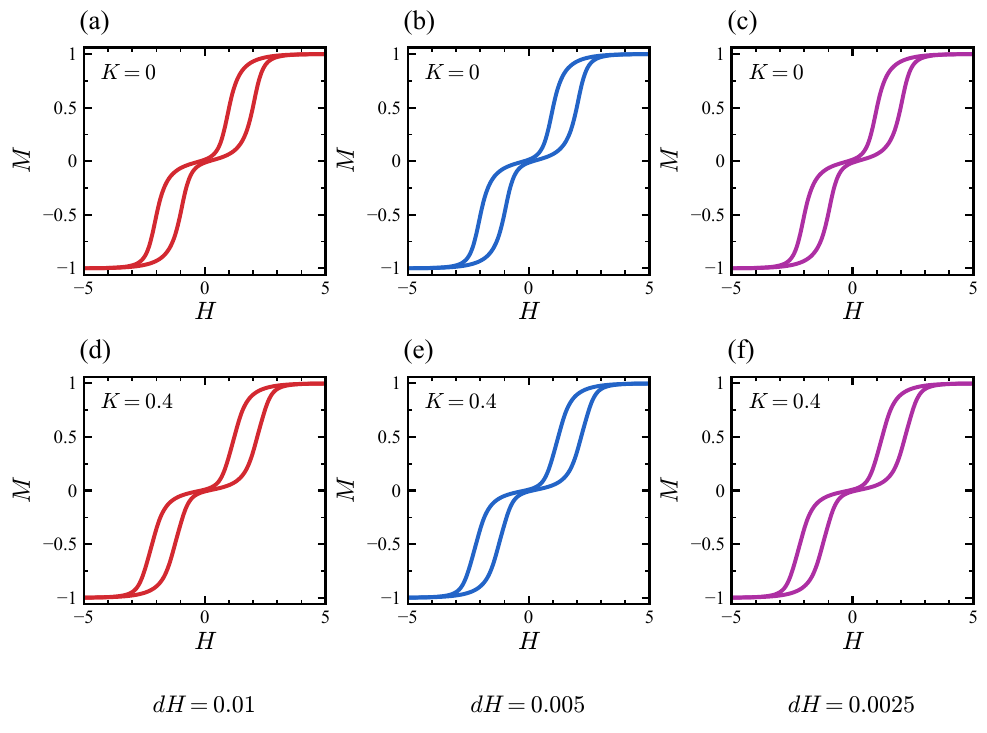}
\caption{Disorder-averaged major hysteresis loops for (a)--(c) $K=0$ and
(d)--(f) $K=0.4$.
From left to right, the columns correspond to $dH=0.01$ (red), $0.005$ (blue),
and $0.0025$ (purple).
Solid lines of the same color show both branches.
All panels show the interval $-5\le H\le5$ and use the same vertical scale.}
\label{fig:major-step}
\end{figure*}

\section{Effect of the field step on the major hysteresis loop}
\label{app:steps}

We compared three field steps for each of two coupling strengths, $K=0$ and
$K=0.4$.
We used AB updates with $L=48$, $J=1$, $\Delta=4.5$, and $\sigma=2$.
Starting from negative saturation, we varied the field along $-20\to20\to-20$.
For each field step, we averaged the magnetization over the same ten disorder
realizations, treating the ascending and descending branches separately.

Reducing the field step by a factor of four barely changes the width of the
major loop [Fig.~\ref{fig:major-step}].
The two field intervals in which the magnetization changes rapidly also remain
nearly unchanged.
For both values of $K$, the mean loop areas at the largest and smallest field
steps differed by less than $0.001\%$.
The loop area is the integral of the difference in magnetization between the
two branches over the full field range.
Changes involving a few spins over a narrow field interval contribute little
to this integral.

Detecting a local oscillation depends on whether any of the sampled fields
fall within the interval in Eq.~\eqref{eq:overlap}.
This interval narrows as $K$ approaches $J/2$ from above.
To test how the field step affects $P_{\mathrm{active}}$ near the threshold,
one must vary the step and the initial field for the same disorder
realizations.


\begin{thebibliography}{32}%
\makeatletter
\providecommand \@ifxundefined [1]{%
 \@ifx{#1\undefined}
}%
\providecommand \@ifnum [1]{%
 \ifnum #1\expandafter \@firstoftwo
 \else \expandafter \@secondoftwo
 \fi
}%
\providecommand \@ifx [1]{%
 \ifx #1\expandafter \@firstoftwo
 \else \expandafter \@secondoftwo
 \fi
}%
\providecommand \natexlab [1]{#1}%
\providecommand \enquote  [1]{``#1''}%
\providecommand \bibnamefont  [1]{#1}%
\providecommand \bibfnamefont [1]{#1}%
\providecommand \citenamefont [1]{#1}%
\providecommand \href@noop [0]{\@secondoftwo}%
\providecommand \href [0]{\begingroup \@sanitize@url \@href}%
\providecommand \@href[1]{\@@startlink{#1}\@@href}%
\providecommand \@@href[1]{\endgroup#1\@@endlink}%
\providecommand \@sanitize@url [0]{\catcode `\\12\catcode `\$12\catcode
  `\&12\catcode `\#12\catcode `\^12\catcode `\_12\catcode `\%12\relax}%
\providecommand \@@startlink[1]{}%
\providecommand \@@endlink[0]{}%
\providecommand \url  [0]{\begingroup\@sanitize@url \@url }%
\providecommand \@url [1]{\endgroup\@href {#1}{\urlprefix }}%
\providecommand \urlprefix  [0]{URL }%
\providecommand \Eprint [0]{\href }%
\providecommand \doibase [0]{https://doi.org/}%
\providecommand \selectlanguage [0]{\@gobble}%
\providecommand \bibinfo  [0]{\@secondoftwo}%
\providecommand \bibfield  [0]{\@secondoftwo}%
\providecommand \translation [1]{[#1]}%
\providecommand \BibitemOpen [0]{}%
\providecommand \bibitemStop [0]{}%
\providecommand \bibitemNoStop [0]{.\EOS\space}%
\providecommand \EOS [0]{\spacefactor3000\relax}%
\providecommand \BibitemShut  [1]{\csname bibitem#1\endcsname}%
\let\auto@bib@innerbib\@empty
\bibitem [{\citenamefont {Fruchart}\ \emph {et~al.}(2021)\citenamefont
  {Fruchart}, \citenamefont {Hanai}, \citenamefont {Littlewood},\ and\
  \citenamefont {Vitelli}}]{ref1}%
  \BibitemOpen
  \bibfield  {author} {\bibinfo {author} {\bibfnamefont {M.}~\bibnamefont
  {Fruchart}}, \bibinfo {author} {\bibfnamefont {R.}~\bibnamefont {Hanai}},
  \bibinfo {author} {\bibfnamefont {P.~B.}\ \bibnamefont {Littlewood}},\ and\
  \bibinfo {author} {\bibfnamefont {V.}~\bibnamefont {Vitelli}},\ }\bibfield
  {title} {\bibinfo {title} {{Non-reciprocal phase transitions}},\ }\href
  {https://doi.org/10.1038/s41586-021-03375-9} {\bibfield  {journal} {\bibinfo
  {journal} {Nature}\ }\textbf {\bibinfo {volume} {592}},\ \bibinfo {pages}
  {363} (\bibinfo {year} {2021})}\BibitemShut {NoStop}%
\bibitem [{\citenamefont {Avni}\ \emph
  {et~al.}(2025{\natexlab{a}})\citenamefont {Avni}, \citenamefont {Fruchart},
  \citenamefont {Martin}, \citenamefont {Seara},\ and\ \citenamefont
  {Vitelli}}]{ref2}%
  \BibitemOpen
  \bibfield  {author} {\bibinfo {author} {\bibfnamefont {Y.}~\bibnamefont
  {Avni}}, \bibinfo {author} {\bibfnamefont {M.}~\bibnamefont {Fruchart}},
  \bibinfo {author} {\bibfnamefont {D.}~\bibnamefont {Martin}}, \bibinfo
  {author} {\bibfnamefont {D.}~\bibnamefont {Seara}},\ and\ \bibinfo {author}
  {\bibfnamefont {V.}~\bibnamefont {Vitelli}},\ }\bibfield  {title} {\bibinfo
  {title} {{Nonreciprocal Ising Model}},\ }\href
  {https://doi.org/10.1103/physrevlett.134.117103} {\bibfield  {journal}
  {\bibinfo  {journal} {Phys. Rev. Lett.}\ }\textbf {\bibinfo {volume} {134}},\
  \bibinfo {pages} {117103} (\bibinfo {year} {2025}{\natexlab{a}})}\BibitemShut
  {NoStop}%
\bibitem [{\citenamefont {Guislain}\ and\ \citenamefont {Bertin}(2023)}]{ref3}%
  \BibitemOpen
  \bibfield  {author} {\bibinfo {author} {\bibfnamefont {L.}~\bibnamefont
  {Guislain}}\ and\ \bibinfo {author} {\bibfnamefont {E.}~\bibnamefont
  {Bertin}},\ }\bibfield  {title} {\bibinfo {title} {{Nonequilibrium Phase
  Transition to Temporal Oscillations in Mean-Field Spin Models}},\ }\href
  {https://doi.org/10.1103/PhysRevLett.130.207102} {\bibfield  {journal}
  {\bibinfo  {journal} {Phys. Rev. Lett.}\ }\textbf {\bibinfo {volume} {130}},\
  \bibinfo {pages} {207102} (\bibinfo {year} {2023})}\BibitemShut {NoStop}%
\bibitem [{\citenamefont {Garcia~Lorenzana}\ \emph {et~al.}(2025)\citenamefont
  {Garcia~Lorenzana}, \citenamefont {Altieri}, \citenamefont {Biroli},
  \citenamefont {Fruchart},\ and\ \citenamefont {Vitelli}}]{ref4}%
  \BibitemOpen
  \bibfield  {author} {\bibinfo {author} {\bibfnamefont {G.}~\bibnamefont
  {Garcia~Lorenzana}}, \bibinfo {author} {\bibfnamefont {A.}~\bibnamefont
  {Altieri}}, \bibinfo {author} {\bibfnamefont {G.}~\bibnamefont {Biroli}},
  \bibinfo {author} {\bibfnamefont {M.}~\bibnamefont {Fruchart}},\ and\
  \bibinfo {author} {\bibfnamefont {V.}~\bibnamefont {Vitelli}},\ }\bibfield
  {title} {\bibinfo {title} {{Nonreciprocal Spin-Glass Transition and Aging}},\
  }\href {https://doi.org/10.1103/PhysRevLett.135.187402} {\bibfield  {journal}
  {\bibinfo  {journal} {Phys. Rev. Lett.}\ }\textbf {\bibinfo {volume} {135}},\
  \bibinfo {pages} {187402} (\bibinfo {year} {2025})}\BibitemShut {NoStop}%
\bibitem [{\citenamefont {Guislain}\ and\ \citenamefont {Bertin}(2024)}]{ref5}%
  \BibitemOpen
  \bibfield  {author} {\bibinfo {author} {\bibfnamefont {L.}~\bibnamefont
  {Guislain}}\ and\ \bibinfo {author} {\bibfnamefont {E.}~\bibnamefont
  {Bertin}},\ }\bibfield  {title} {\bibinfo {title} {{Collective oscillations
  in a three-dimensional spin model with non-reciprocal interactions}},\ }\href
  {https://doi.org/10.1088/1742-5468/ad72dc} {\bibfield  {journal} {\bibinfo
  {journal} {J. Stat. Mech.: Theory Exp.}\ }\textbf {\bibinfo {volume}
  {2024}}\bibinfo  {number} { (09)},\ \bibinfo {pages} {093210}}\BibitemShut
  {NoStop}%
\bibitem [{\citenamefont {Blom}\ \emph {et~al.}(2026)\citenamefont {Blom},
  \citenamefont {Thiele},\ and\ \citenamefont {Godec}}]{ref6}%
  \BibitemOpen
\bibfield  {number} {  }\bibfield  {author} {\bibinfo {author} {\bibfnamefont
  {K.}~\bibnamefont {Blom}}, \bibinfo {author} {\bibfnamefont {U.}~\bibnamefont
  {Thiele}},\ and\ \bibinfo {author} {\bibfnamefont {A.}~\bibnamefont
  {Godec}},\ }\bibfield  {title} {\bibinfo {title} {{Dynamic models for two
  nonreciprocally coupled fields: A microscopic derivation for zero, one, and
  two conservation laws}},\ }\href
  {https://doi.org/10.21468/SciPostPhys.20.1.005} {\bibfield  {journal}
  {\bibinfo  {journal} {SciPost Phys.}\ }\textbf {\bibinfo {volume} {20}},\
  \bibinfo {pages} {005} (\bibinfo {year} {2026})}\BibitemShut {NoStop}%
\bibitem [{\citenamefont {Avni}\ \emph
  {et~al.}(2025{\natexlab{b}})\citenamefont {Avni}, \citenamefont {Fruchart},
  \citenamefont {Martin}, \citenamefont {Seara},\ and\ \citenamefont
  {Vitelli}}]{ref7}%
  \BibitemOpen
  \bibfield  {author} {\bibinfo {author} {\bibfnamefont {Y.}~\bibnamefont
  {Avni}}, \bibinfo {author} {\bibfnamefont {M.}~\bibnamefont {Fruchart}},
  \bibinfo {author} {\bibfnamefont {D.}~\bibnamefont {Martin}}, \bibinfo
  {author} {\bibfnamefont {D.}~\bibnamefont {Seara}},\ and\ \bibinfo {author}
  {\bibfnamefont {V.}~\bibnamefont {Vitelli}},\ }\bibfield  {title} {\bibinfo
  {title} {{Dynamical phase transitions in the nonreciprocal Ising model}},\
  }\href {https://doi.org/10.1103/physreve.111.034124} {\bibfield  {journal}
  {\bibinfo  {journal} {Phys. Rev. E}\ }\textbf {\bibinfo {volume} {111}},\
  \bibinfo {pages} {034124} (\bibinfo {year} {2025}{\natexlab{b}})}\BibitemShut
  {NoStop}%
\bibitem [{\citenamefont {Blom}\ \emph {et~al.}(2025)\citenamefont {Blom},
  \citenamefont {Thiele},\ and\ \citenamefont {Godec}}]{ref8}%
  \BibitemOpen
  \bibfield  {author} {\bibinfo {author} {\bibfnamefont {K.}~\bibnamefont
  {Blom}}, \bibinfo {author} {\bibfnamefont {U.}~\bibnamefont {Thiele}},\ and\
  \bibinfo {author} {\bibfnamefont {A.}~\bibnamefont {Godec}},\ }\bibfield
  {title} {\bibinfo {title} {{Local order controls the onset of oscillations in
  the nonreciprocal Ising model}},\ }\href
  {https://doi.org/10.1103/PhysRevE.111.024207} {\bibfield  {journal} {\bibinfo
   {journal} {Phys. Rev. E}\ }\textbf {\bibinfo {volume} {111}},\ \bibinfo
  {pages} {024207} (\bibinfo {year} {2025})}\BibitemShut {NoStop}%
\bibitem [{\citenamefont {Liu}\ \emph {et~al.}(2026)\citenamefont {Liu},
  \citenamefont {Wu}, \citenamefont {Li},\ and\ \citenamefont {Xiao}}]{ref9}%
  \BibitemOpen
  \bibfield  {author} {\bibinfo {author} {\bibfnamefont {Z.}~\bibnamefont
  {Liu}}, \bibinfo {author} {\bibfnamefont {X.}~\bibnamefont {Wu}}, \bibinfo
  {author} {\bibfnamefont {Y.}~\bibnamefont {Li}},\ and\ \bibinfo {author}
  {\bibfnamefont {L.}~\bibnamefont {Xiao}},\ }\bibfield  {title} {\bibinfo
  {title} {{Local pair correlations and network geometry govern collective
  oscillations in nonreciprocal Ising networks}},\ }\href
  {https://doi.org/10.1016/j.chaos.2026.119342} {\bibfield  {journal} {\bibinfo
   {journal} {Chaos Solitons Fractals}\ }\textbf {\bibinfo {volume} {213}},\
  \bibinfo {pages} {119342} (\bibinfo {year} {2026})}\BibitemShut {NoStop}%
\bibitem [{\citenamefont {{Arjun R}}\ and\ \citenamefont {{A. V. Anil
  Kumar}}(2026)}]{ref10}%
  \BibitemOpen
  \bibfield  {author} {\bibinfo {author} {\bibnamefont {{Arjun R}}}\ and\
  \bibinfo {author} {\bibnamefont {{A. V. Anil Kumar}}},\ }\bibfield  {title}
  {\bibinfo {title} {{Kinetic random-field nonreciprocal Ising model}},\ }\href
  {https://doi.org/10.1103/wn2c-d2hn} {\bibfield  {journal} {\bibinfo
  {journal} {Phys. Rev. E}\ }\textbf {\bibinfo {volume} {113}},\ \bibinfo
  {pages} {034101} (\bibinfo {year} {2026})}\BibitemShut {NoStop}%
\bibitem [{\citenamefont {Keim}\ \emph {et~al.}(2019)\citenamefont {Keim},
  \citenamefont {Paulsen}, \citenamefont {Zeravcic}, \citenamefont {Sastry},\
  and\ \citenamefont {Nagel}}]{ref11}%
  \BibitemOpen
  \bibfield  {author} {\bibinfo {author} {\bibfnamefont {N.~C.}\ \bibnamefont
  {Keim}}, \bibinfo {author} {\bibfnamefont {J.~D.}\ \bibnamefont {Paulsen}},
  \bibinfo {author} {\bibfnamefont {Z.}~\bibnamefont {Zeravcic}}, \bibinfo
  {author} {\bibfnamefont {S.}~\bibnamefont {Sastry}},\ and\ \bibinfo {author}
  {\bibfnamefont {S.~R.}\ \bibnamefont {Nagel}},\ }\bibfield  {title} {\bibinfo
  {title} {{Memory formation in matter}},\ }\href
  {https://doi.org/10.1103/revmodphys.91.035002} {\bibfield  {journal}
  {\bibinfo  {journal} {Rev. Mod. Phys.}\ }\textbf {\bibinfo {volume} {91}},\
  \bibinfo {pages} {035002} (\bibinfo {year} {2019})}\BibitemShut {NoStop}%
\bibitem [{\citenamefont {Mungan}\ \emph {et~al.}(2026)\citenamefont {Mungan},
  \citenamefont {Cl{\'e}ment}, \citenamefont {Vandembroucq},\ and\
  \citenamefont {Sastry}}]{ref12}%
  \BibitemOpen
  \bibfield  {author} {\bibinfo {author} {\bibfnamefont {M.}~\bibnamefont
  {Mungan}}, \bibinfo {author} {\bibfnamefont {E.}~\bibnamefont {Cl{\'e}ment}},
  \bibinfo {author} {\bibfnamefont {D.}~\bibnamefont {Vandembroucq}},\ and\
  \bibinfo {author} {\bibfnamefont {S.}~\bibnamefont {Sastry}},\ }\bibfield
  {title} {\bibinfo {title} {{Self-Organization, Memory, and Learning: From
  Driven Disordered Systems to Living Matter}},\ }\href
  {https://doi.org/10.1146/annurev-conmatphys-082225-051908} {\bibfield
  {journal} {\bibinfo  {journal} {Annu. Rev. Condens. Matter Phys.}\ }\textbf
  {\bibinfo {volume} {17}},\ \bibinfo {pages} {207} (\bibinfo {year}
  {2026})}\BibitemShut {NoStop}%
\bibitem [{\citenamefont {Lindeman}\ \emph {et~al.}(2025)\citenamefont
  {Lindeman}, \citenamefont {Jalowiec},\ and\ \citenamefont {Keim}}]{ref13}%
  \BibitemOpen
  \bibfield  {author} {\bibinfo {author} {\bibfnamefont {C.~W.}\ \bibnamefont
  {Lindeman}}, \bibinfo {author} {\bibfnamefont {T.~R.}\ \bibnamefont
  {Jalowiec}},\ and\ \bibinfo {author} {\bibfnamefont {N.~C.}\ \bibnamefont
  {Keim}},\ }\bibfield  {title} {\bibinfo {title} {{Generalizing multiple
  memories from a single drive: The hysteron latch}},\ }\href
  {https://doi.org/10.1126/sciadv.adr5933} {\bibfield  {journal} {\bibinfo
  {journal} {Sci. Adv.}\ }\textbf {\bibinfo {volume} {11}},\ \bibinfo {pages}
  {eadr5933} (\bibinfo {year} {2025})}\BibitemShut {NoStop}%
\bibitem [{\citenamefont {Priyanka}\ \emph {et~al.}(2026)\citenamefont
  {Priyanka}, \citenamefont {Nisoli},\ and\ \citenamefont {Shokef}}]{ref14}%
  \BibitemOpen
  \bibfield  {author} {\bibinfo {author} {\bibfnamefont {P.}~\bibnamefont
  {Priyanka}}, \bibinfo {author} {\bibfnamefont {C.}~\bibnamefont {Nisoli}},\
  and\ \bibinfo {author} {\bibfnamefont {Y.}~\bibnamefont {Shokef}},\
  }\bibfield  {title} {\bibinfo {title} {{Memory of topologically constrained
  disorder in Shakti artificial spin ice}},\ }\href
  {https://doi.org/10.1088/1367-2630/ae887d} {\bibfield  {journal} {\bibinfo
  {journal} {New J. Phys.}\ }\textbf {\bibinfo {volume} {28}},\ \bibinfo
  {pages} {084601} (\bibinfo {year} {2026})}\BibitemShut {NoStop}%
\bibitem [{\citenamefont {Middleton}(1992)}]{ref15}%
  \BibitemOpen
  \bibfield  {author} {\bibinfo {author} {\bibfnamefont {A.~A.}\ \bibnamefont
  {Middleton}},\ }\bibfield  {title} {\bibinfo {title} {{Asymptotic uniqueness
  of the sliding state for charge-density waves}},\ }\href
  {https://doi.org/10.1103/physrevlett.68.670} {\bibfield  {journal} {\bibinfo
  {journal} {Phys. Rev. Lett.}\ }\textbf {\bibinfo {volume} {68}},\ \bibinfo
  {pages} {670} (\bibinfo {year} {1992})}\BibitemShut {NoStop}%
\bibitem [{\citenamefont {{Aldrin B E}}\ \emph {et~al.}(2026)\citenamefont
  {{Aldrin B E}}, \citenamefont {Rosso},\ and\ \citenamefont
  {{Sumedha}}}]{ref16}%
  \BibitemOpen
  \bibfield  {author} {\bibinfo {author} {\bibnamefont {{Aldrin B E}}},
  \bibinfo {author} {\bibfnamefont {A.}~\bibnamefont {Rosso}},\ and\ \bibinfo
  {author} {\bibnamefont {{Sumedha}}},\ }\bibfield  {title} {\bibinfo {title}
  {{Discontinuity in the distribution of field increments between avalanches in
  the non-Abelian random field Blume-Emery-Griffiths model with no passing
  violation}},\ }\href {https://doi.org/10.1103/cntx-4q81} {\bibfield
  {journal} {\bibinfo  {journal} {Phys. Rev. E}\ }\textbf {\bibinfo {volume}
  {113}},\ \bibinfo {pages} {034131} (\bibinfo {year} {2026})}\BibitemShut
  {NoStop}%
\bibitem [{\citenamefont {Sethna}\ \emph {et~al.}(1993)\citenamefont {Sethna},
  \citenamefont {Dahmen}, \citenamefont {Kartha}, \citenamefont {Krumhansl},
  \citenamefont {Roberts},\ and\ \citenamefont {Shore}}]{ref17}%
  \BibitemOpen
  \bibfield  {author} {\bibinfo {author} {\bibfnamefont {J.~P.}\ \bibnamefont
  {Sethna}}, \bibinfo {author} {\bibfnamefont {K.}~\bibnamefont {Dahmen}},
  \bibinfo {author} {\bibfnamefont {S.}~\bibnamefont {Kartha}}, \bibinfo
  {author} {\bibfnamefont {J.~A.}\ \bibnamefont {Krumhansl}}, \bibinfo {author}
  {\bibfnamefont {B.~W.}\ \bibnamefont {Roberts}},\ and\ \bibinfo {author}
  {\bibfnamefont {J.~D.}\ \bibnamefont {Shore}},\ }\bibfield  {title} {\bibinfo
  {title} {{Hysteresis and hierarchies: Dynamics of disorder-driven first-order
  phase transformations}},\ }\href
  {https://doi.org/10.1103/physrevlett.70.3347} {\bibfield  {journal} {\bibinfo
   {journal} {Phys. Rev. Lett.}\ }\textbf {\bibinfo {volume} {70}},\ \bibinfo
  {pages} {3347} (\bibinfo {year} {1993})}\BibitemShut {NoStop}%
\bibitem [{\citenamefont {Teunisse}\ and\ \citenamefont {van
  Hecke}(2025)}]{ref18}%
  \BibitemOpen
  \bibfield  {author} {\bibinfo {author} {\bibfnamefont {M.}~\bibnamefont
  {Teunisse}}\ and\ \bibinfo {author} {\bibfnamefont {M.}~\bibnamefont {van
  Hecke}},\ }\bibfield  {title} {\bibinfo {title} {{Transition graphs of
  interacting hysterons: structure, design, organization and statistics}},\
  }\href {https://doi.org/10.1098/rsos.250753} {\bibfield  {journal} {\bibinfo
  {journal} {R. Soc. Open Sci.}\ }\textbf {\bibinfo {volume} {12}},\ \bibinfo
  {pages} {250753} (\bibinfo {year} {2025})}\BibitemShut {NoStop}%
\bibitem [{\citenamefont {Mungan}\ and\ \citenamefont {Terzi}(2019)}]{ref19}%
  \BibitemOpen
  \bibfield  {author} {\bibinfo {author} {\bibfnamefont {M.}~\bibnamefont
  {Mungan}}\ and\ \bibinfo {author} {\bibfnamefont {M.~M.}\ \bibnamefont
  {Terzi}},\ }\bibfield  {title} {\bibinfo {title} {{The Structure of State
  Transition Graphs in Systems with Return Point Memory: I. General Theory}},\
  }\href {https://doi.org/10.1007/s00023-019-00807-1} {\bibfield  {journal}
  {\bibinfo  {journal} {Ann. Henri Poincar{\'e}}\ }\textbf {\bibinfo {volume}
  {20}},\ \bibinfo {pages} {2819} (\bibinfo {year} {2019})}\BibitemShut
  {NoStop}%
\bibitem [{\citenamefont {Deutsch}\ \emph {et~al.}(2004)\citenamefont
  {Deutsch}, \citenamefont {Dhar},\ and\ \citenamefont {Narayan}}]{ref20}%
  \BibitemOpen
  \bibfield  {author} {\bibinfo {author} {\bibfnamefont {J.~M.}\ \bibnamefont
  {Deutsch}}, \bibinfo {author} {\bibfnamefont {A.}~\bibnamefont {Dhar}},\ and\
  \bibinfo {author} {\bibfnamefont {O.}~\bibnamefont {Narayan}},\ }\bibfield
  {title} {\bibinfo {title} {{Return to Return Point Memory}},\ }\href
  {https://doi.org/10.1103/PhysRevLett.92.227203} {\bibfield  {journal}
  {\bibinfo  {journal} {Phys. Rev. Lett.}\ }\textbf {\bibinfo {volume} {92}},\
  \bibinfo {pages} {227203} (\bibinfo {year} {2004})}\BibitemShut {NoStop}%
\bibitem [{\citenamefont {Pierce}\ \emph {et~al.}(2007)\citenamefont {Pierce},
  \citenamefont {Buechler}, \citenamefont {Sorensen}, \citenamefont {Kevan},
  \citenamefont {Jagla}, \citenamefont {Deutsch}, \citenamefont {Mai},
  \citenamefont {Narayan}, \citenamefont {Davies}, \citenamefont {Liu},
  \citenamefont {Zimanyi}, \citenamefont {Katzgraber}, \citenamefont {Hellwig},
  \citenamefont {Fullerton}, \citenamefont {Fischer},\ and\ \citenamefont
  {Kortright}}]{ref21}%
  \BibitemOpen
  \bibfield  {author} {\bibinfo {author} {\bibfnamefont {M.~S.}\ \bibnamefont
  {Pierce}}, \bibinfo {author} {\bibfnamefont {C.~R.}\ \bibnamefont
  {Buechler}}, \bibinfo {author} {\bibfnamefont {L.~B.}\ \bibnamefont
  {Sorensen}}, \bibinfo {author} {\bibfnamefont {S.~D.}\ \bibnamefont {Kevan}},
  \bibinfo {author} {\bibfnamefont {E.~A.}\ \bibnamefont {Jagla}}, \bibinfo
  {author} {\bibfnamefont {J.~M.}\ \bibnamefont {Deutsch}}, \bibinfo {author}
  {\bibfnamefont {T.}~\bibnamefont {Mai}}, \bibinfo {author} {\bibfnamefont
  {O.}~\bibnamefont {Narayan}}, \bibinfo {author} {\bibfnamefont {J.~E.}\
  \bibnamefont {Davies}}, \bibinfo {author} {\bibfnamefont {K.}~\bibnamefont
  {Liu}}, \bibinfo {author} {\bibfnamefont {G.~T.}\ \bibnamefont {Zimanyi}},
  \bibinfo {author} {\bibfnamefont {H.~G.}\ \bibnamefont {Katzgraber}},
  \bibinfo {author} {\bibfnamefont {O.}~\bibnamefont {Hellwig}}, \bibinfo
  {author} {\bibfnamefont {E.~E.}\ \bibnamefont {Fullerton}}, \bibinfo {author}
  {\bibfnamefont {P.}~\bibnamefont {Fischer}},\ and\ \bibinfo {author}
  {\bibfnamefont {J.~B.}\ \bibnamefont {Kortright}},\ }\bibfield  {title}
  {\bibinfo {title} {{Disorder-induced magnetic memory: Experiments and
  theories}},\ }\href {https://doi.org/10.1103/PhysRevB.75.144406} {\bibfield
  {journal} {\bibinfo  {journal} {Phys. Rev. B}\ }\textbf {\bibinfo {volume}
  {75}},\ \bibinfo {pages} {144406} (\bibinfo {year} {2007})}\BibitemShut
  {NoStop}%
\bibitem [{\citenamefont {Chesnel}\ \emph {et~al.}(2016)\citenamefont
  {Chesnel}, \citenamefont {Safsten}, \citenamefont {Rytting},\ and\
  \citenamefont {Fullerton}}]{ref22}%
  \BibitemOpen
  \bibfield  {author} {\bibinfo {author} {\bibfnamefont {K.}~\bibnamefont
  {Chesnel}}, \bibinfo {author} {\bibfnamefont {A.}~\bibnamefont {Safsten}},
  \bibinfo {author} {\bibfnamefont {M.}~\bibnamefont {Rytting}},\ and\ \bibinfo
  {author} {\bibfnamefont {E.~E.}\ \bibnamefont {Fullerton}},\ }\bibfield
  {title} {\bibinfo {title} {{Shaping nanoscale magnetic domain memory in
  exchange-coupled ferromagnets by field cooling}},\ }\href
  {https://doi.org/10.1038/ncomms11648} {\bibfield  {journal} {\bibinfo
  {journal} {Nat. Commun.}\ }\textbf {\bibinfo {volume} {7}},\ \bibinfo {pages}
  {11648} (\bibinfo {year} {2016})}\BibitemShut {NoStop}%
\bibitem [{\citenamefont {Aldrin}\ \emph {et~al.}(2022)\citenamefont {Aldrin},
  \citenamefont {Khaleque},\ and\ \citenamefont {{Sumedha}}}]{ref23}%
  \BibitemOpen
  \bibfield  {author} {\bibinfo {author} {\bibfnamefont {B.~E.}\ \bibnamefont
  {Aldrin}}, \bibinfo {author} {\bibfnamefont {A.}~\bibnamefont {Khaleque}},\
  and\ \bibinfo {author} {\bibnamefont {{Sumedha}}},\ }\bibfield  {title}
  {\bibinfo {title} {{Hysteresis and return point memory in the random-field
  Blume-Capel model}},\ }\href {https://doi.org/10.1103/physreve.106.014129}
  {\bibfield  {journal} {\bibinfo  {journal} {Phys. Rev. E}\ }\textbf {\bibinfo
  {volume} {106}},\ \bibinfo {pages} {014129} (\bibinfo {year}
  {2022})}\BibitemShut {NoStop}%
\bibitem [{\citenamefont {Blume}(1966)}]{ref24}%
  \BibitemOpen
  \bibfield  {author} {\bibinfo {author} {\bibfnamefont {M.}~\bibnamefont
  {Blume}},\ }\bibfield  {title} {\bibinfo {title} {{Theory of the First-Order
  Magnetic Phase Change in UO$_2$}},\ }\href
  {https://doi.org/10.1103/physrev.141.517} {\bibfield  {journal} {\bibinfo
  {journal} {Phys. Rev.}\ }\textbf {\bibinfo {volume} {141}},\ \bibinfo {pages}
  {517} (\bibinfo {year} {1966})}\BibitemShut {NoStop}%
\bibitem [{\citenamefont {Capel}(1966)}]{ref25}%
  \BibitemOpen
  \bibfield  {author} {\bibinfo {author} {\bibfnamefont {H.~W.}\ \bibnamefont
  {Capel}},\ }\bibfield  {title} {\bibinfo {title} {{On the possibility of
  first-order phase transitions in Ising systems of triplet ions with
  zero-field splitting}},\ }\href
  {https://doi.org/10.1016/0031-8914(66)90027-9} {\bibfield  {journal}
  {\bibinfo  {journal} {Physica}\ }\textbf {\bibinfo {volume} {32}},\ \bibinfo
  {pages} {966} (\bibinfo {year} {1966})}\BibitemShut {NoStop}%
\bibitem [{\citenamefont {{Arjun R}}\ \emph {et~al.}(2026)\citenamefont {{Arjun
  R}}, \citenamefont {Patra},\ and\ \citenamefont {{A. V. Anil
  Kumar}}}]{ref26}%
  \BibitemOpen
  \bibfield  {author} {\bibinfo {author} {\bibnamefont {{Arjun R}}}, \bibinfo
  {author} {\bibfnamefont {P.~P.}\ \bibnamefont {Patra}},\ and\ \bibinfo
  {author} {\bibnamefont {{A. V. Anil Kumar}}},\ }\bibfield  {title} {\bibinfo
  {title} {{Nonreciprocal Blume-Capel model with antisymmetric single-ion
  anisotropies}},\ }\href {https://doi.org/10.1103/y4b1-q6l7} {\bibfield
  {journal} {\bibinfo  {journal} {Phys. Rev. E}\ }\textbf {\bibinfo {volume}
  {113}},\ \bibinfo {pages} {064140} (\bibinfo {year} {2026})}\BibitemShut
  {NoStop}%
\bibitem [{\citenamefont {Baconnier}\ \emph {et~al.}(2025)\citenamefont
  {Baconnier}, \citenamefont {Teunisse},\ and\ \citenamefont {van
  Hecke}}]{ref27}%
  \BibitemOpen
  \bibfield  {author} {\bibinfo {author} {\bibfnamefont {P.}~\bibnamefont
  {Baconnier}}, \bibinfo {author} {\bibfnamefont {M.~H.}\ \bibnamefont
  {Teunisse}},\ and\ \bibinfo {author} {\bibfnamefont {M.}~\bibnamefont {van
  Hecke}},\ }\bibfield  {title} {\bibinfo {title} {{Dynamic Self-Loops in
  Networks of Passive and Active Binary Elements}},\ }\href
  {https://doi.org/10.1103/x1b1-rynn} {\bibfield  {journal} {\bibinfo
  {journal} {Phys. Rev. Lett.}\ }\textbf {\bibinfo {volume} {135}},\ \bibinfo
  {pages} {207402} (\bibinfo {year} {2025})}\BibitemShut {NoStop}%
\bibitem [{\citenamefont {Mataragkas}\ \emph {et~al.}(2025)\citenamefont
  {Mataragkas}, \citenamefont {Vasilopoulos}, \citenamefont {Fytas},\ and\
  \citenamefont {Kim}}]{ref28}%
  \BibitemOpen
  \bibfield  {author} {\bibinfo {author} {\bibfnamefont {D.}~\bibnamefont
  {Mataragkas}}, \bibinfo {author} {\bibfnamefont {A.}~\bibnamefont
  {Vasilopoulos}}, \bibinfo {author} {\bibfnamefont {N.~G.}\ \bibnamefont
  {Fytas}},\ and\ \bibinfo {author} {\bibfnamefont {D.-H.}\ \bibnamefont
  {Kim}},\ }\bibfield  {title} {\bibinfo {title} {{Tricriticality and
  finite-size scaling in the triangular Blume-Capel ferromagnet}},\ }\href
  {https://doi.org/10.1103/PhysRevResearch.7.013214} {\bibfield  {journal}
  {\bibinfo  {journal} {Phys. Rev. Research}\ }\textbf {\bibinfo {volume}
  {7}},\ \bibinfo {pages} {013214} (\bibinfo {year} {2025})}\BibitemShut
  {NoStop}%
\bibitem [{\citenamefont {Shi}\ \emph {et~al.}(2026)\citenamefont {Shi},
  \citenamefont {Moessner}, \citenamefont {Alert},\ and\ \citenamefont
  {Bukov}}]{ref29}%
  \BibitemOpen
  \bibfield  {author} {\bibinfo {author} {\bibfnamefont {Y.-B.}\ \bibnamefont
  {Shi}}, \bibinfo {author} {\bibfnamefont {R.}~\bibnamefont {Moessner}},
  \bibinfo {author} {\bibfnamefont {R.}~\bibnamefont {Alert}},\ and\ \bibinfo
  {author} {\bibfnamefont {M.}~\bibnamefont {Bukov}},\ }\bibfield  {title}
  {\bibinfo {title} {{Hamiltonian description of non-reciprocal
  interactions}},\ }\href {https://doi.org/10.1038/s41567-026-03317-0}
  {\bibfield  {journal} {\bibinfo  {journal} {Nat. Phys.}\ }\textbf {\bibinfo
  {volume} {22}},\ \bibinfo {pages} {1350} (\bibinfo {year}
  {2026})}\BibitemShut {NoStop}%
\bibitem [{\citenamefont {{Sumedha}}\ and\ \citenamefont {{Aldrin B
  E}}(2026)}]{ref30}%
  \BibitemOpen
  \bibfield  {author} {\bibinfo {author} {\bibnamefont {{Sumedha}}}\ and\
  \bibinfo {author} {\bibnamefont {{Aldrin B E}}},\ }\bibfield  {title}
  {\bibinfo {title} {{Glauber Dynamics Phase Transitions in Athermal Random
  Field Blume--Capel and Blume--Emery--Griffiths Models}},\ }\href
  {https://doi.org/10.1007/s10955-026-03731-x} {\bibfield  {journal} {\bibinfo
  {journal} {J. Stat. Phys.}\ }\textbf {\bibinfo {volume} {193}},\ \bibinfo
  {pages} {171} (\bibinfo {year} {2026})}\BibitemShut {NoStop}%
\end{thebibliography}
\end{document}